\pdfoutput=1
\documentclass[aps,prb,reprint,superscriptaddress,longbibliography,floatfix,amsmath,amssymb]{revtex4-2}

\usepackage{graphicx}
\usepackage{bm}
\usepackage[utf8]{inputenc}

\newcommand{\nh}{\mathbf{n}}
\newcommand{\nus}{\boldsymbol{\nu}}
\newcommand{\q}{\mathbf{q}}
\newcommand{\G}{\bm{\Gamma}}
\newcommand{\ds}{\Delta\sigma}
\newcommand{\ii}{\mathrm{i}}

\begin{document}

\title{Octupolar magneto-optics of altermagnets: Spin conservation, spin--orbit coupling, and surfaces}

\author{Shun Zhou}
\email{zsphys@mail.jnmc.edu.cn}
\affiliation{School of Medical Information Engineering, Jining Medical University, Rizhao 276826, Shandong, China}
\affiliation{Robinson Research Institute, Victoria University of Wellington, Lower Hutt 5010, New Zealand}
\author{Fangwei Han}
\affiliation{School of Medical Information Engineering, Jining Medical University, Rizhao 276826, Shandong, China}
\author{Qi Zhang}
\affiliation{School of Medical Information Engineering, Jining Medical University, Rizhao 276826, Shandong, China}
\author{Shen V. Chong}
\email{shen.chong@vuw.ac.nz}
\affiliation{Robinson Research Institute, Victoria University of Wellington, Lower Hutt 5010, New Zealand}

\begin{abstract}
The spin-splitter conductivity $\ds$, the difference between the conductivities of the two spin channels, is the transport property that makes altermagnets attractive for spintronics, yet magneto-optics at zero photon wave vector does not see it. We develop the first-principles theory of the octupolar magneto-optical response of altermagnets, the time-odd antisymmetric conductivity at second order in the wave vector $\q$ of light, and apply it to CrSb, RuO$_2$, and KV$_2$Se$_2$O. Without spin--orbit coupling (SOC), the continuity equation of each spin fixes this response through $\ds$, exactly for a relaxation that conserves the particle number of each spin. A constant broadening, which lets each spin density decay at a rate $1/\tau$, only replaces the prefactor $1/\omega$ of this relation by $1/(\omega+\ii/\tau)$, for interband and intraband transitions alike. SOC adds orbital currents generated by the spin-conserving part $\lambda L_zS_z$ of the atomic coupling $\lambda\mathbf{L}\cdot\mathbf{S}$, which grow in proportion to $\lambda$ in the visible and overtake the spin part at 1.7~eV in RuO$_2$ and 2.2~eV in KV$_2$Se$_2$O; in the $g$-wave CrSb, where $\ds$ vanishes, the whole response comes from SOC. At surfaces the same continuity equation removes the low-order SOC-free surface terms on faces normal to the N\'eel vector that receive no spin, whereas $\q$-independent Hall sheets dominate transmission through films. Among ten surfaces only KV$_2$Se$_2$O(001) meets all conditions for a clean readout. There the oblique-incidence Kerr angles near 0.8~eV, 0.8--1.8~$\mu$rad, give the complex $\ds_{xx}$ through closed-form factors fixed by the diagonal dielectric functions. Because $\ds_{xx}$ is intraband at these energies, they also yield the dc spin-splitter ratio.
\end{abstract}

\maketitle

\section{Introduction}

\begin{figure*}[t]
\includegraphics[width=\textwidth]{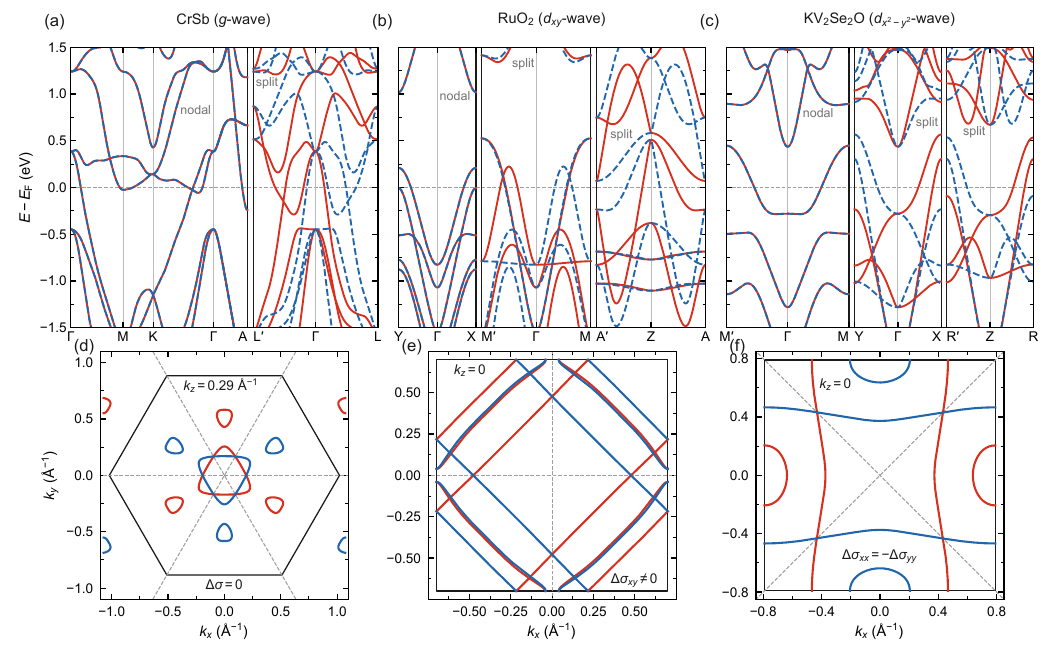}
\caption{\label{fig1}Spin splitting of the three altermagnets without SOC. (a)--(c) Bands of spin up (red, solid) and spin down (blue, dashed) relative to the Fermi energy $E_\mathrm{F}$, along paths that lie in nodal planes, where the two spins are degenerate, and along paths through the directions of largest splitting. (d)--(f) Fermi contours at $k_z=0.29$~\AA$^{-1}$, halfway between $\Gamma$ and A, for CrSb and at $k_z=0$ for RuO$_2$ and KV$_2$Se$_2$O; dashed lines mark the nodal planes and solid black lines the zone boundary. The forms of the spin-splitter conductivity $\ds$ follow from the symmetry class.}
\end{figure*}

Altermagnets are collinear magnets with compensated moments whose bands are spin split without spin--orbit coupling (SOC), because a rotation or a mirror rather than a translation or inversion relates the two magnetic sublattices~\cite{Smejkal2022PRX,Smejkal2022PRXlandscape,Mazin2022PRX,Hayami2019JPSJ,Yuan2020PRB}. Photoemission resolved this splitting in MnTe and CrSb~\cite{Krempasky2024Nature,Reimers2024NatCommun,Ding2024PRL}. Its transport counterpart is the spin-splitter effect, in which an electric field drives different charge currents in the two spin channels, so that a charge current carries a spin current~\cite{Naka2019NatCommun,GonzalezHernandez2021PRL}. The strength of the effect is set by the spin-splitter conductivity $\ds=\sigma_{\uparrow}-\sigma_{\downarrow}$, with spins quantized along the N\'eel vector. The effect was invoked to explain spin-torque experiments on RuO$_2$~\cite{Bose2022NatElectron,Bai2022PRL,Karube2022PRL}, whose magnetic order is itself debated~\cite{Berlijn2017PRL,Hiraishi2024PRL,Kessler2024npjSpintronics}. At finite frequency $\ds$ governs the optical spin conductivity~\cite{Hodt2026PRB} and underlies the spin polarization generated by linearly polarized light~\cite{Weber2024arXiv}. CrSb, RuO$_2$, and KV$_2$Se$_2$O represent the three common symmetry classes, $g$-wave, $d_{xy}$-wave, and $d_{x^2-y^2}$-wave, which Fig.~\ref{fig1} displays through their spin-resolved bands and Fermi contours.

Magneto-optics measures the antisymmetric conductivity at zero photon wave vector $\q$, the Hall conductivity, which the magnetic point groups of these materials forbid for their N\'eel orientations~\cite{Smejkal2022NatRevMater}. Where strain~\cite{Sun2025NanoLett} or a lower symmetry, as in MnTe and hematite, allows it, it reflects the Berry curvature and SOC rather than $\ds$~\cite{Rooj2026arXiv,Pan2025arXiv}, and the quantum metric adds a symmetric, Voigt-type anisotropy~\cite{Li2025arXiv,Rooj2026arXiv}. Magnetic multipoles beyond the dipole appear instead in the $\q$ dependence of the optical response~\cite{Hornreich1968PR,Krichevtsov1993JPCM,Tokura2018NatCommun,Graham1992PhilMag}, which first-principles methods have treated at first order in $\q$, as for natural optical activity~\cite{Malashevich2010PRB,Zabalo2023PRL,Urru2025PRB}. The magnetic octupole of altermagnets~\cite{Sato2026npjQM,Martinelli2026PRR,Buiarelli2025PRB,Sato2025arXiv} gives a time-odd antisymmetric response at order $q^2$, which we call the octupolar magneto-optical response. \=Oik\'e \textit{et al.} predicted microradian Faraday rotation from it in tight-binding models that coupled the magnetic field of the light to the spin, and treated the signal as a bulk property of transmission at normal incidence~\cite{Oike2026arXiv}. Other optical probes of altermagnetic order include linear magnetobirefringence~\cite{Sunko2025arXiv}, photon drag~\cite{Ghorashi2026arXiv}, spin-resolved absorption~\cite{BagheriTagani2026arXiv}, and octupolar second-harmonic generation in CoF$_2$~\cite{Usachev2026PRL}. These proposals treat the optical signal as a fingerprint of the magnetic order and its multipoles rather than as a measurement of a transport coefficient.

In a real crystal this view leaves three questions open. At finite $\q$ the current contains, besides the Bloch-velocity current, the magnetization currents of the spin and of the atomic orbital moments, and it has not been determined which of them carries the octupolar response, nor whether the spin part is tied to a transport coefficient. SOC, which activates the orbital currents, differs by an order of magnitude among the candidate materials, from $\lambda\approx0.03$~eV for the V $3d$ states at the Fermi level of KV$_2$Se$_2$O to $\lambda\approx0.4$~eV for Sb $5p$ in CrSb, with $\lambda$ the atomic coupling constant, and its share of the spectrum is unknown. Finally, light probes a metal only within its skin depth and is transmitted only through films of comparable thickness, so surface terms of the same symmetry as the bulk response can mask it.

The answers decide whether octupolar magneto-optics can measure $\ds$, which has so far been inferred from spin-torque devices whose interpretation depends on interfaces~\cite{Bose2022NatElectron,Bai2022PRL,Karube2022PRL}, and at which faces and photon energies. In KV$_2$Se$_2$O the same measurement would also settle the debated stacking~\cite{Jiang2025NatPhys,Sun2025PRB,Thapa2026arXiv,Gu2026arXiv}.

In this work we develop the first-principles theory of the octupolar magneto-optical response and apply it to CrSb, RuO$_2$, and KV$_2$Se$_2$O. We evaluate the finite-$\q$ Kubo formula with covariant vertices built from Wannier functions and their position matrix, including the magnetization currents of the spin and of the atomic orbital moments, and we compute bulk-truncated slabs for the surface terms. We find that without SOC the continuity equation of each spin determines the octupolar response through $\ds$, exactly for a relaxation that conserves the particle number of each spin. The same continuity equation fixes the spin deposited at a surface, so the SOC-free response has no low-order surface terms on faces normal to the N\'eel vector that receive no spin. SOC adds orbital currents generated by $\lambda L_zS_z$, which grow in proportion to the atomic coupling $\lambda$ and overtake the spin part above a crossover frequency that shifts with $\lambda$. On KV$_2$Se$_2$O(001), the only one of ten surfaces that meets all conditions for a clean readout, the oblique-incidence Kerr angles near 0.8~eV give the complex $\ds_{xx}$ through closed-form factors set by the diagonal dielectric functions and, because $\ds_{xx}$ is intraband there, the dc spin-splitter ratio. A companion Letter summarizes these results~\cite{Letter}. Sections~\ref{sec:formalism}--\ref{sec:readout} present the formalism, the spin-conservation identity, the orbital currents, the surface terms, and the readout, and Appendices~\ref{app:models} and \ref{app:convergence} the electronic structure and the numerical convergence.

\section{Formalism}
\label{sec:formalism}

\subsection{Octupolar response}

We write the part of the conductivity tensor at angular frequency $\omega$ and wave vector $\q$ that is even in $\q$, odd under time reversal $\mathcal{T}$, and antisymmetric in its indices through an axial vector $\G$,
\begin{equation}
\sigma^A_{ij}(\q,\omega)=\epsilon_{ijk}\Gamma_k(\q,\omega),
\label{eq:Gamma}
\end{equation}
with $\epsilon_{ijk}$ the Levi-Civita symbol. $\G$ changes sign with the N\'eel vector and is therefore the domain-odd part of the response. For the time dependence $e^{-\ii\omega t}$ it enters the dielectric tensor as
\begin{equation}
\delta\varepsilon_{ij}=\frac{\ii\,\epsilon_{ijk}\Gamma_k}{\varepsilon_0\omega},
\label{eq:deps_general}
\end{equation}
with $\varepsilon_0$ the vacuum permittivity. At $\q=0$, $\G$ is the Hall conductivity, which the magnetic point groups of the three materials forbid for the N\'eel vector along $\mathbf{c}$, and the three crystals are centrosymmetric, so no bulk term is linear in $\q$. $\G$ therefore starts at order $q^2$, the octupolar order.

\subsection{Finite-$\q$ Kubo formula}

We evaluate the Kubo conductivity~\cite{Kubo1957JPSJ} of a Wannier model~\cite{Marzari2012RMP} at finite $\q$,
\begin{equation}
\sigma_{ij}(\q,\omega)=-\frac{\ii e^2}{\hbar N_k\Omega}\sum_{\mathbf{k}}\sum_{mn}\frac{F_{mn}\,J^i_{mn}\,(J^j_{mn})^*}{E_{mn}+\hbar\omega+\ii\delta},
\label{eq:kubo}
\end{equation}
where $E_{mn}=E_m(\mathbf{k}-\q/2)-E_n(\mathbf{k}+\q/2)$, $F_{mn}$ is the Fermi--Dirac occupation of state $m$ minus that of state $n$, divided by $E_{mn}$, which tends to the energy derivative of the occupation for $E_{mn}\to0$, $N_k$ is the number of $\mathbf{k}$ points, $\Omega$ the cell volume, and $\delta=\hbar/\tau$ a Lorentzian broadening with $\tau$ the relaxation time. The matrix elements $J_{mn}=\langle m,\mathbf{k}-\q/2|\mathbf{J}(\q)|n,\mathbf{k}+\q/2\rangle$ are those of the current vertex, written in units of energy times length,
\begin{equation}
\mathbf{J}(\q)=\mathbf{J}^\mathrm{orb}(\q)+\ii g_s\frac{\hbar^2}{2m_e}\,\q\times\mathbf{S}+\ii\frac{\hbar^2}{2m_e}\,\q\times\mathbf{L},
\label{eq:vertex}
\end{equation}
with $m_e$ the electron mass, $g_s=2$ the spin $g$ factor, and $\mathbf{S}$ and $\mathbf{L}$ the spin and the atomic orbital angular momentum in units of $\hbar$. The first term is the orbital (Bloch-velocity) current, and the other two are the magnetization currents $\ii\q\times\mathbf{M}$, with $\mathbf{M}$ the magnetization of the spin and of the atomic orbital moments. Products of the orbital vertex with itself, with the spin term, and with the atomic orbital term define the orbital--orbital (OO), orbital--spin (OS), and orbital--atomic-moment (OL) channels. Products of two magnetization currents already carry $q^2$, and the time-odd antisymmetric part of the magnetization correlation that they multiply transforms at $\q=0$ like a net moment, which the magnetic point groups forbid. In these centrosymmetric crystals they therefore start at fourth order in $q$.

At finite $\q$ the vertices must include the Wannier position matrix to be covariant~\cite{Wang2006PRB,Yates2007PRB,IbanezAzpiroz2022SciPost}. With $\mathbf{k}_a=\mathbf{k}-\q/2$ and $\mathbf{k}_b=\mathbf{k}+\q/2$, the density vertex is the Wilson line $W(\mathbf{k}_a,\mathbf{k}_b)$ of the Wannier connection $\mathbf{A}(\mathbf{k})$, the Fourier transform of the Wannier position matrix with the Wannier centers removed from its diagonal. With the covariant current vertex at $\q=0$, $\mathbf{J}_0=\partial_{\mathbf{k}}H-\ii[\mathbf{A},H]$, where $H(\mathbf{k})$ is the Wannier Hamiltonian, the orbital current vertex is
\begin{equation}
\mathbf{J}^\mathrm{orb}(\mathbf{k},\q)=\frac{1}{2}\sum_{\pm}W(\mathbf{k}_a,\mathbf{k}_\pm)\,\mathbf{J}_0(\mathbf{k}_\pm)\,W(\mathbf{k}_\pm,\mathbf{k}_b),
\label{eq:Jorb}
\end{equation}
with $\mathbf{k}_\pm=\mathbf{k}_a+\xi_\pm\q$ at the Gauss--Legendre nodes $\xi_\pm=(1\pm1/\sqrt{3})/2$. The magnetization vertices are dressed symmetrically with $W(\mathbf{k}_a,\mathbf{k}_b)$. For $\mathbf{A}=0$ the construction reduces to the point-like (Peierls) vertex.

The $\q$-even antisymmetric part follows from calculations at $\pm\q$ and $\q=0$, with $|\q|=0.005$~\AA$^{-1}$, as the mean of the antisymmetric conductivities at $\q$ and $-\q$ minus that at $\q=0$. The $\mathbf{k}$ sums are accumulated as histograms of $E_{mn}$, so that the broadening can be chosen afterwards.

\subsection{Symmetry-allowed forms}

For the N\'eel vector along $\mathbf{c}$, with unit vector $\nh$, the magnetic point group is $6'/m'mm'$ for CrSb and $4'/mm'm$ for RuO$_2$ and KV$_2$Se$_2$O. With $x\parallel\mathbf{a}$ and $z\parallel\mathbf{c}$, the most general $\G$ to order $q^2$ is
\begin{align}
\text{CrSb:}\quad&\G=\gamma\,(2q_xq_y,\;q_x^2-q_y^2,\;0),\nonumber\\
\text{RuO}_2\text{:}\quad&\G=(\alpha_\mathrm{R}q_yq_z,\;\alpha_\mathrm{R}q_xq_z,\;\beta_\mathrm{R}q_xq_y),\label{eq:forms}\\
\text{KV}_2\text{Se}_2\text{O:}\quad&\G=(-\alpha q_xq_z,\;\alpha q_yq_z,\;\beta(q_x^2-q_y^2)),\nonumber
\end{align}
with complex, frequency-dependent coefficients $\gamma$, $\alpha_\mathrm{R}$, $\beta_\mathrm{R}$, $\alpha$, and $\beta$. Light propagating along $\hat{\mathbf{q}}=\q/q$ is rotated by the projection $\G\cdot\hat{\mathbf{q}}$. In CrSb it is $\gamma\,q_y(3q_x^2-q_y^2)/q$, which vanishes for propagation along $\mathbf{c}$ and is largest along $y$; we compute $\gamma$ from $\sigma^A_{zx}$ with $\q\parallel\hat{\mathbf{y}}$. For RuO$_2$ we take $\beta_\mathrm{R}$ from $\q\parallel\hat{\mathbf{x}}+\hat{\mathbf{y}}$ and $\alpha_\mathrm{R}$ from $\q\parallel\hat{\mathbf{x}}+\hat{\mathbf{z}}$, and for KV$_2$Se$_2$O both $\alpha$ and $\beta$ from $\q\parallel\hat{\mathbf{x}}+\hat{\mathbf{z}}$.

\subsection{Observables and models}

The Faraday angle $\Phi_\mathrm{F}$ of a film is the domain-odd amplitude converted from the ordinary into the extraordinary propagation mode of the uniaxial medium after propagation through the film, relative to the incident amplitude, to first order in $\delta\varepsilon$ and without interface reflections. The complex Kerr angles of a semi-infinite crystal, $\Phi_\mathrm{s}=r_\mathrm{ps}/r_\mathrm{ss}$ and $\Phi_\mathrm{p}=r_\mathrm{sp}/r_\mathrm{pp}$, with the first index of the reflection amplitude $r$ for the reflected and the second for the incident polarization, have the rotation as real and the ellipticity as imaginary part; they follow from the $4\times4$ transfer-matrix method~\cite{Berreman1972JOSA}, the domain-odd part being $[\Phi(+\G)-\Phi(-\G)]/2$. At oblique incidence the in-plane wave vector is fixed by the angle of incidence; for the normal component, which differs between the two refracted modes, we take their mean, a choice that affects only terms containing $q_z$~\cite{Agranovich1984}.

The Wannier models are built from density functional calculations with SOC, and SOC-free models from collinear calculations of each spin (Appendix~\ref{app:models}). To vary SOC we add atomic terms $\lambda\mathbf{L}\cdot\mathbf{S}$ to the SOC-free models, with $\lambda$ fitted to the on-site blocks of the SOC models (Ru $4d$: 0.208~eV, Sb $5p$: 0.390~eV, Se $4p$: 0.208~eV). The broadening $\hbar/\tau$ is set by the room-temperature resistivity for CrSb (0.055~eV) and RuO$_2$ (0.04~eV) and taken as 0.05~eV for KV$_2$Se$_2$O.

\section{Spin conservation and the spin-splitter conductivity}
\label{sec:spin}

\subsection{The identity}
\label{sec:identity}

Without SOC the spin component along $\nh$ is conserved, and the Hamiltonian splits into blocks of spin parallel ($\uparrow$) and antiparallel ($\downarrow$) to $\nh$. The orbital vertex does not connect the blocks, so in the OS channel only the component $S_\parallel=\mathbf{S}\cdot\nh=\pm1/2$ survives, and each block has spinless time-reversal symmetry, which removes the OO and OL channels from the $\mathcal{T}$-odd response. Within one block the spin vertex of Eq.~(\ref{eq:vertex}) is $\ii g_s(\hbar^2/2m_e)S_\parallel\,(\q\times\nh)$ times the density vertex $\rho_{mn}=\langle m,\mathbf{k}-\q/2|e^{-\ii\q\cdot\mathbf{r}}|n,\mathbf{k}+\q/2\rangle$. Particle conservation in each block, $[H,e^{-\ii\q\cdot\mathbf{r}}]=-(\q\cdot\mathbf{J}_0)\,e^{-\ii\q\cdot\mathbf{r}}+O(q^2)$, with $\mathbf{r}$ the position operator, ties the density vertex to the current,
\begin{equation}
\rho_{mn}=-\frac{\q\cdot(\mathbf{J}_0)_{mn}}{E_m-E_n}+O(q^2)\qquad(m\neq n),
\label{eq:density}
\end{equation}
where $E_m$ and $E_n$ are the band energies at $\mathbf{k}$. Each transition within one block thus enters the OS channel with the numerator $(J_0^i)_{mn}(J_0^k)_{mn}^*$ of the charge conductivity of that spin, multiplied by $\pm g_s\hbar^2q_kq_l/(4m_e)$, a Levi-Civita factor, and $1/(E_m-E_n)$. Together with the denominator of Eq.~(\ref{eq:kubo}), the identity $1/[a(a+b)]=[1/a-1/(a+b)]/b$, with $a=E_m-E_n$ and $b=\hbar\omega+\ii\delta$, splits each transition into its contribution to the charge conductivity $\sigma_\uparrow$ or $\sigma_\downarrow$ of its spin and a static term with a frequency-independent numerator, both divided by $b$. The part of the static terms symmetric in the Cartesian indices cancels between the transitions $m\to n$ and $n\to m$, and their antisymmetric part sums to the anomalous Hall conductivity of the block, which vanishes by spinless time-reversal symmetry, so the static terms drop out of the sum over transitions. The intraband transitions, for which $E_{mm}\simeq-\hbar\mathbf{v}\cdot\q$ with $\mathbf{v}$ the band velocity, contribute at order $q^2$ the intraband conductivity of each spin divided by $\omega+\ii\delta/\hbar$. Summing the transitions therefore gives the $\G^{(0)}$ below with $1/\omega$ replaced by $1/(\omega+\ii\delta/\hbar)$. For a relaxation that conserves the particle number of each spin the prefactor is $1/\omega$ (Sec.~\ref{sec:relaxation}), and
\begin{equation}
\G^{(0)}(\q,\omega)=-\frac{\ii\hbar}{2m_e\omega}\left[\q\,(\nh\cdot\ds\cdot\q)-\nh\,(\q\cdot\ds\cdot\q)\right],
\label{eq:identity}
\end{equation}
where the superscript marks the SOC-free part and $\ds(\omega)=\sigma_\uparrow(\omega)-\sigma_\downarrow(\omega)$ contains interband and intraband terms. Equation~(\ref{eq:identity}) holds at order $q^2$ in linear response.

The light field $\mathbf{E}$ drives the spin current $\ds\,\mathbf{E}$, whose divergence at wave vector $\q$ builds up, within a time $1/\omega$, an oscillating spin density. Its magnetization $\mathbf{M}$ radiates through the current $\ii\q\times\mathbf{M}$. The divergence and the curl each bring one power of $q$, and the accumulation time brings $1/\omega$. With $q\sim\omega/c$, where $c$ is the speed of light, Eqs.~(\ref{eq:deps_general}) and (\ref{eq:identity}) make the SOC-free octupolar dielectric response equal, up to a geometric factor of order one, to $\ds$ in units of $\varepsilon_0\omega_C=6.87\times10^9$~S/m, with $\omega_C=m_ec^2/\hbar$ the Compton angular frequency. The frequency enters only through $\ds(\omega)$.

For $\nh\parallel\mathbf{c}$, $\nh\cdot\ds\cdot\q=0$ in all three materials, and Eq.~(\ref{eq:identity}) reduces to $\G^{(0)}=(\ii\hbar/2m_e\omega)(\q\cdot\ds\cdot\q)\,\hat{\mathbf{z}}$. In RuO$_2$ only $\ds_{xy}$ is nonzero, so $\beta_\mathrm{R}^{(0)}=\ii\hbar\ds_{xy}/(m_e\omega)$ and $\alpha_\mathrm{R}^{(0)}=0$. In KV$_2$Se$_2$O, $\ds_{xx}=-\ds_{yy}$, so $\beta^{(0)}=\ii\hbar\ds_{xx}/(2m_e\omega)$ and $\alpha^{(0)}=0$. In CrSb the uniform spin-splitter conductivity vanishes by the $g$-wave symmetry [Fig.~\ref{fig1}(d)], and so does $\G^{(0)}$: the whole octupolar response of CrSb comes from SOC.

Without SOC, $\ds$ does not depend on the direction of $\nh$, because the spin space can be rotated independently of the lattice. The SOC-free part of $\G$ therefore follows the N\'eel vector through the geometric factor of Eq.~(\ref{eq:identity}), while its $\q$ dependence stays tied to the lattice. The Faraday-active projection $\G^{(0)}\cdot\q\propto q^2(\nh\cdot\ds\cdot\q)-(\nh\cdot\q)(\q\cdot\ds\cdot\q)$ vanishes for light propagating along $\nh$. For RuO$_2$ and light along $\hat{\mathbf{x}}+\hat{\mathbf{y}}+\hat{\mathbf{z}}$, turning $\nh$ from $\hat{\mathbf{z}}$ to $\hat{\mathbf{x}}$ changes $\G^{(0)}$ from $\propto(0,0,-2)$ to $\propto(-1,1,1)$ and the Faraday-active projection by a factor $-1/2$; the Kubo calculation for $\nh\parallel\hat{\mathbf{x}}$ gives three components of equal norm, as this form requires.

\=Oik\'e \textit{et al.} split the orbital--spin cross term of their Kubo expression into a Drude-like term and a Zeeman quantum-geometric term~\cite{Oike2026arXiv}. Without SOC, Eq.~(\ref{eq:identity}) identifies them as the intraband and interband parts of $\ds$.

\subsection{Relaxation and the full conductivity}
\label{sec:relaxation}

Built transition by transition from Eq.~(\ref{eq:density}), the interband OS spectra of the SOC-free models of KV$_2$Se$_2$O and RuO$_2$ agree with those of Eq.~(\ref{eq:kubo}) to 0.04\% and 0.2\% (rms, 0.4--3.1~eV, $\hbar/\tau=0.1$~eV). The full response also contains the intraband terms and depends on how the electrons relax. To compare it with $\ds$, we compute $\sigma_\uparrow$ and $\sigma_\downarrow$ directly, by diagonalizing the two spin blocks separately at $\q=0$ on the meshes of the finite-$\q$ runs.

\begin{figure*}[t]
\includegraphics[width=\textwidth]{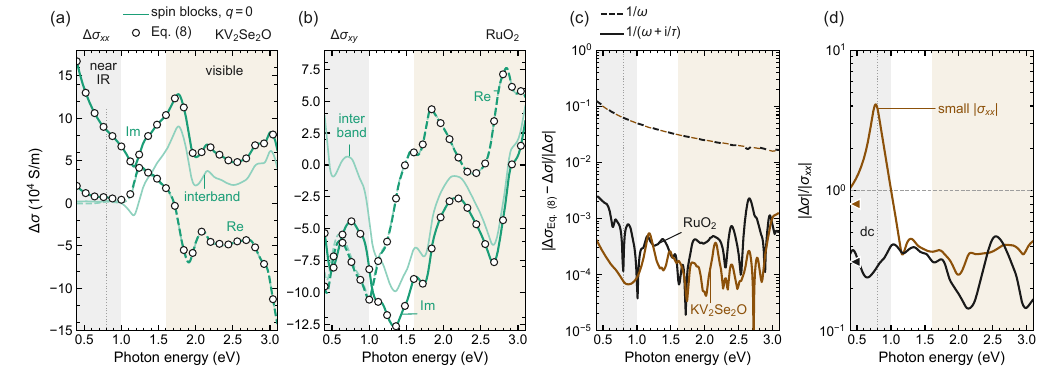}
\caption{\label{fig2}Spin-splitter conductivity and the spin-conservation identity, $\hbar/\tau=0.05$~eV. (a) $\ds_{xx}$ of KV$_2$Se$_2$O and (b) $\ds_{xy}$ of RuO$_2$ from the two spin blocks at $\q=0$: imaginary (solid) and real (dashed) parts, with the interband part in light color, and $\ds$ obtained from the finite-$\q$ orbital--spin response through Eq.~(\ref{eq:identity}) with $1/\omega$ replaced by $1/(\omega+\ii/\tau)$ (circles). (c) Relative deviation of $\ds$ obtained in this way from the direct $\ds$, with $1/(\omega+\ii/\tau)$ (solid) and with $1/\omega$ (dashed; the two materials nearly coincide). (d) $|\ds|/|\sigma_{xx}|$ and the dc ratios $|\Delta D/D|$ for currents along $\hat{\mathbf{x}}$ (KV$_2$Se$_2$O) and $\hat{\mathbf{x}}+\hat{\mathbf{y}}$ (RuO$_2$) (triangles).}
\end{figure*}

The constant broadening $\delta$ in Eq.~(\ref{eq:kubo}) relaxes each spin density toward zero at the rate $1/\tau$ rather than toward local equilibrium, so it does not conserve particle number. The continuity equation of each spin then reads $-\ii(\omega+\ii/\tau)\,\delta s+\nabla\cdot\mathbf{j}_\mathrm{s}=0$, with $\delta s$ and $\mathbf{j}_\mathrm{s}$ the differences between the charge densities and between the currents of the two spins, and the spin accumulates over a time $1/(\omega+\ii/\tau)$ instead of $1/\omega$. In line with Sec.~\ref{sec:identity}, the finite-$\q$ OS response follows Eq.~(\ref{eq:identity}) with $1/\omega$ replaced by $1/(\omega+\ii/\tau)$ to 0.04\% in KV$_2$Se$_2$O and 0.09\% in RuO$_2$ (rms, 0.4--3.1~eV), for interband and intraband transitions alike [Figs.~\ref{fig2}(a)--\ref{fig2}(c)]. Read with $1/\omega$, it deviates from Eq.~(\ref{eq:identity}) by $1/|\omega\tau+\ii|$, which amounts to 9.0\% in KV$_2$Se$_2$O and 8.1\% in RuO$_2$ (rms) between 0.4 and 1.0~eV [Fig.~\ref{fig2}(c)]. A relaxation that conserves the particle number of each spin~\cite{Mermin1970PRB} restores the factor $1/\omega$, and Eq.~(\ref{eq:identity}) then holds as written. At 0.8~eV the difference between the two forms changes the phase of the complex Kerr angles of KV$_2$Se$_2$O (Sec.~\ref{sec:readout}) by $3.6^\circ$ and their modulus by 0.2\%.

\subsection{Spin-splitter spectra}
\label{sec:spectra}

Figure~\ref{fig2} shows the two spin-splitter spectra. In KV$_2$Se$_2$O the intraband part carries 96--100\% of $|\ds_{xx}|$ between 0.4 and 1.0~eV, so that $\ds_{xx}\simeq\ii\Delta D_{xx}/(\omega+\ii/\tau)$ there, with $\Delta D_{xx}=D_{\uparrow,xx}-D_{\downarrow,xx}$ the difference of the spin-resolved Drude weights. At 0.8~eV, $\ds_{xx}=(0.70+8.60\ii)\times10^4$~S/m, of which $(0.17+0.26\ii)\times10^4$~S/m is interband, and $\ds_{xx}/(\varepsilon_0\omega_C)=(1.0+12.5\ii)\times10^{-6}$. The spin-resolved Drude weights give $\Delta D_{xx}/D_{xx}=0.80$, with $D_{xx}=D_{\uparrow,xx}+D_{\downarrow,xx}$, and the intraband part of the finite-$\q$ OS response gives $\Delta D_{xx}$ through Eq.~(\ref{eq:identity}) to within 2\%. For a spin-independent relaxation time this ratio is the dc spin-splitter ratio $\ds_{xx}/\sigma_{xx}$. Near 0.8~eV the intraband and interband parts of $\mathrm{Im}\,\sigma_{xx}$ nearly cancel at the screened plasma edge, so that $|\ds_{xx}|$ is 3.9 times $|\sigma_{xx}|$ there [Fig.~\ref{fig2}(d)].

RuO$_2$ behaves differently. Between 0.4 and 1.0~eV the intraband part carries only 28--85\% of $|\ds_{xy}|$, and at 0.8~eV the real part of $\ds_{xy}=(-8.28-4.61\ii)\times10^4$~S/m comes almost entirely from interband transitions, $(-7.99+0.07\ii)\times10^4$~S/m. For currents along $\hat{\mathbf{x}}+\hat{\mathbf{y}}$ the dc ratio is $|\Delta D/D|=0.31$, and the finite-$\q$ OS response gives $\Delta D$ to within 3\%. The ratio $|\ds_{xy}|/|\sigma_{xx}|$ stays between 0.14 and 0.47 from 0.4 to 3.1~eV [Fig.~\ref{fig2}(d)]. A near-infrared octupolar signal of RuO$_2$ would therefore measure a $\ds_{xy}(\omega)$ with a large interband part that does not reduce to a dc quantity, whereas in KV$_2$Se$_2$O it measures the Drude part.

\section{Spin--orbit-activated orbital currents}
\label{sec:soc}

\subsection{Which part of SOC acts}

SOC adds a part of $\G$ that spin conservation does not fix. We split the atomic coupling, with $z\parallel\nh$, into $\lambda L_zS_z$, which conserves $S_z$, and the spin-flip part $\lambda(L_xS_x+L_yS_y)$, and add each to the SOC-free models with $\lambda$ reduced to one quarter of its fitted value. Table~\ref{tab:socparts} projects the change of each channel onto the change produced by the full coupling. In both materials and all three components, $\lambda L_zS_z$ accounts for the change of the OO and OL channels and the spin-flip part for the SOC-induced change of the OS channel, and the two parts add up to the full change within 9\%. With only $\lambda L_zS_z$, $S_z$ is still conserved and the transverse spin vertex stays closed, and the projection of its effect on the change of the OS channel is at most 0.03 in magnitude.

\begin{table}[t]
\caption{\label{tab:socparts}Projection of the SOC-induced change of each channel, for $\lambda L_zS_z$ alone and for the spin-flip part alone, onto the change produced by the full $\lambda\mathbf{L}\cdot\mathbf{S}$, with $\lambda$ at one quarter of its fitted value ($24\times24\times18$ and $24\times24\times35$ meshes for CrSb and RuO$_2$, 1200~K, $\hbar/\tau=0.1$~eV). $\gamma$ is the CrSb coefficient and $\beta_\mathrm{R}$ and $\alpha_\mathrm{R}$ are the RuO$_2$ coefficients of Eq.~(\ref{eq:forms}). The last column gives the relative deviation of the sum of the two parts from the full change.}
\begin{ruledtabular}
\begin{tabular}{llccc}
 & Channel & $\lambda L_zS_z$ & Spin flip & Deviation of sum\\
\hline
CrSb, $\gamma$ & OO & 0.98 & 0.03 & 0.04\\
 & OS & 0.00 & 1.00 & 0.08\\
 & OL & 1.02 & $-0.01$ & 0.01\\
RuO$_2$, $\beta_\mathrm{R}$ & OO & 1.02 & $-0.01$ & 0.02\\
 & OS & $-0.03$ & 0.97 & 0.001\\
 & OL & 0.97 & 0.04 & 0.02\\
RuO$_2$, $\alpha_\mathrm{R}$ & OO & 0.97 & 0.04 & 0.03\\
 & OS & 0.00 & 0.99 & 0.09\\
 & OL & 0.97 & 0.03 & 0.02\\
\end{tabular}
\end{ruledtabular}
\end{table}

$\lambda L_zS_z$ acts on the two spin blocks as opposite orbital Zeeman terms $\pm\lambda L_z/2$. Because the altermagnetic order relates the orbital environments of the two spins by a lattice operation, their orbital Hall-type responses cancel at $\q=0$ but add at order $q^2$. Unlike the spin part, this orbital part has no continuity equation behind it and no closed form; to first order it is $\lambda$ times an orbital Zeeman response function of the band structure.

\begin{figure*}[t]
\includegraphics[width=\textwidth]{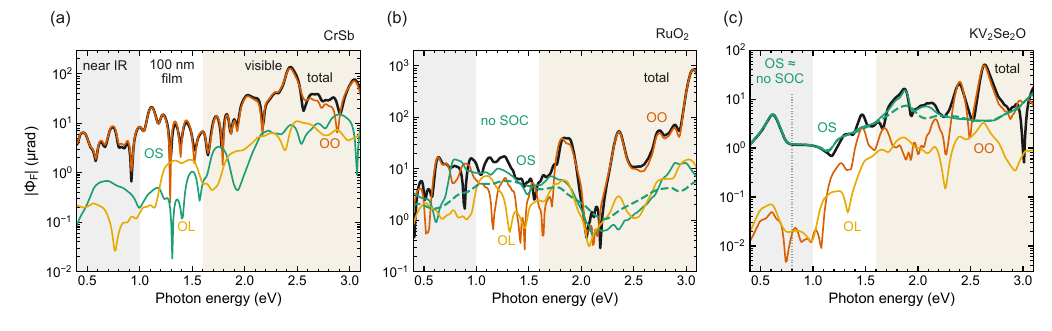}
\caption{\label{fig3}Bulk Faraday angles $|\Phi_\mathrm{F}|$ of 100~nm films resolved into the orbital--orbital (OO), orbital--spin (OS), and orbital--atomic-moment (OL) channels: (a) CrSb along $\hat{\mathbf{y}}$, $\hbar/\tau=0.055$~eV; (b) RuO$_2$ along $\hat{\mathbf{x}}+\hat{\mathbf{y}}+\hat{\mathbf{z}}$, 0.04~eV; (c) KV$_2$Se$_2$O along $\hat{\mathbf{x}}+\hat{\mathbf{z}}$, 0.05~eV. The total (black) is the sum of the three complex channel angles; dashed lines in (b) and (c) show the SOC-free models. Shading: near infrared (0.4--1.0~eV) and visible (1.6--3.1~eV).}
\end{figure*}

\subsection{Channel-resolved Faraday spectra}

Figure~\ref{fig3} resolves the bulk Faraday angles into the three channels. Because $\Phi_\mathrm{F}$ is linear in $\G$, the complex channel angles $\Phi_\kappa$ add up to $\Phi_\mathrm{F}$, and we define the weight of channel $\kappa$ over an energy range as $\sum\mathrm{Re}(\Phi_\kappa\Phi_\mathrm{F}^*)/\sum|\Phi_\mathrm{F}|^2$; the weights add up to one and can be negative.

In CrSb the OO channel carries the response at all energies, with weights of 1.05 in the near infrared and 0.91 in the visible (OS 0.03, OL 0.05); the Faraday angle peaks at 137~$\mu$rad at 2.44~eV. In RuO$_2$ the near-infrared response is shared between OO (0.55) and OS (0.45), and the Faraday angle of the SOC-free model is 0.27 of the full one (rms); the visible response, with a peak of 840~$\mu$rad at 3.07~eV, is OO alone (1.00), and the SOC-free model gives only 0.02 of it. In KV$_2$Se$_2$O, whose SOC is weak, the near-infrared response is OS alone (weight 1.02), and the SOC-free model gives 1.02 of it, whereas the visible response is OO (0.78), OS (0.19), and OL (0.03), and the SOC-free model gives 0.38 of it. The visible response of all three materials is thus carried mainly by orbital currents, and only the near infrared of KV$_2$Se$_2$O follows Eq.~(\ref{eq:identity}).

\subsection{Scaling with $\lambda$ and the crossover frequency}

\begin{figure*}[t]
\includegraphics[width=\textwidth]{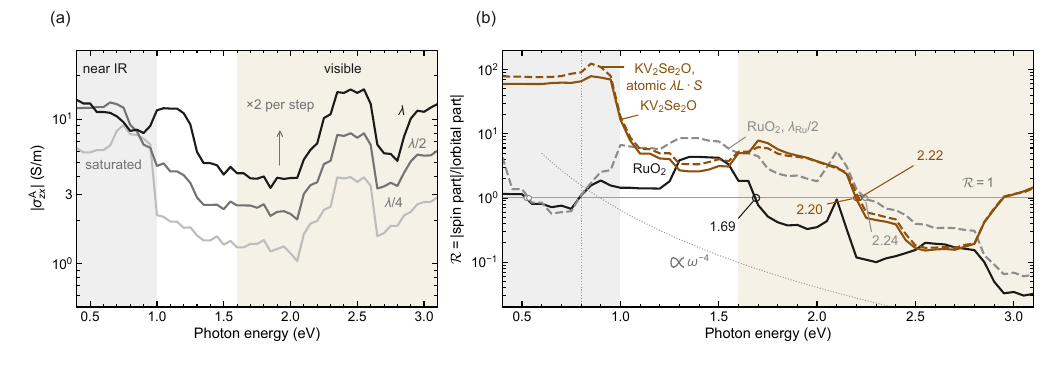}
\caption{\label{fig4}Scaling of the orbital part with SOC, $\hbar/\tau=0.05$~eV. (a) $|\sigma^A_{zx}|$ of CrSb ($\q\parallel\hat{\mathbf{y}}$) with the atomic coupling scaled to $\lambda/4$, $\lambda/2$, and $\lambda$ ($72\times72\times54$ mesh, 1200~K). (b) Ratio $\mathcal{R}$ of the spin (SOC-free) part to the orbital (SOC-induced) part of $\G$ for RuO$_2$ ($\beta_\mathrm{R}$), with the spinor SOC model and with $\lambda_\mathrm{Ru}$ halved, and for KV$_2$Se$_2$O ($\beta$), with the spinor model and with atomic $\lambda\mathbf{L}\cdot\mathbf{S}$. Both parts are rms averages over a 0.3~eV window. Circles mark where $\mathcal{R}$ falls through one, with the photon energies of the main crossings in eV; the dotted line is $\propto\omega^{-4}$.}
\end{figure*}

The competition between the spin part and the SOC-induced orbital part can be turned into a criterion for the frequency at which the latter takes over, once its dependence on $\lambda$ is known. In CrSb, where the whole response is induced by SOC, each doubling of $\lambda$ from $\lambda/4$ to $\lambda$ increases the rms $|\sigma^A_{zx}|$ by a factor of 2.0--2.5 in the windows 1.0--1.6 and 2.4--3.1~eV [Fig.~\ref{fig4}(a)]. Its rms value grows from 1.72 to 3.46 to 8.69~S/m between 1.0 and 1.6~eV and from 3.05 to 6.28 to 12.6~S/m between 2.4 and 3.1~eV. Between 0.4 and 1.0~eV it no longer grows from $\lambda/2$ to $\lambda$ (10.7~S/m in both cases): the near-infrared orbital response saturates at the full coupling. In norm over 0.4--3.6~eV ($\hbar/\tau=0.1$~eV), atomic SOC on Sb alone gives 0.93 of the response with SOC on both elements, and on Cr alone 0.47, so the two contributions do not add. In the same norm the atomic $\lambda\mathbf{L}\cdot\mathbf{S}$ gives 0.96 and 0.95 of the OS and OL channels of the spinor model but only 0.73 of the OO channel; the remainder of the latter may come from SOC between neighboring sites. In RuO$_2$, halving $\lambda_\mathrm{Ru}$ to 0.104~eV reduces the orbital part to 0.50--0.61 of its value between 2.4 and 3.1~eV.

We call the SOC-free part $\G^{(0)}$ the spin part and the SOC-induced difference $\G-\G^{(0)}$, which also contains the SOC-induced OS term, the orbital part. The spin part follows $\ds(\omega)/\omega$ and decreases with frequency, while the orbital part increases toward the visible absorption. Their ratio $\mathcal{R}(\omega)=|\G^{(0)}|/|\G-\G^{(0)}|$ [Fig.~\ref{fig4}(b)] falls through one at 1.69~eV in RuO$_2$ and at 2.20~eV in KV$_2$Se$_2$O ($\hbar/\tau=0.05$~eV; 2.16 and 2.42~eV for 0.1~eV). For $\hbar/\tau=0.05$~eV, $\mathcal{R}$ of RuO$_2$ also dips below one between 0.52 and 0.8~eV, where the two parts are comparable. Between 0.6 and 2.8~eV, KV$_2$Se$_2$O gives $|\G^{(0)}|\propto\omega^{-1.1}$, $|\G-\G^{(0)}|\propto\omega^{2.2\text{--}2.9}$, and $\mathcal{R}\propto\omega^{-3.4}$ to $\omega^{-4.0}$ for the two broadenings.

These scalings give a criterion for the crossover. If the orbital part grows as $\lambda\omega^\eta$ and the spin part decreases as $\omega^{-\zeta}$, the crossover frequency $\omega^*$, where $\mathcal{R}=1$, scales as
\begin{equation}
\omega^*\propto\lambda^{-1/(\eta+\zeta)}.
\label{eq:crossover}
\end{equation}
With $\eta+\zeta=3.4$--4.0, halving $\lambda$ raises $\omega^*$ by a factor of 1.19--1.23. In RuO$_2$ the crossover moves from 1.69 to 2.24~eV ($\hbar/\tau=0.05$~eV) and from 2.16 to 2.47~eV (0.1~eV) when $\lambda_\mathrm{Ru}$ is halved, factors of 1.33 and 1.14 that bracket this estimate; the halved spectrum comes from the atomic $\lambda\mathbf{L}\cdot\mathbf{S}$ on a coarser mesh. Equation~(\ref{eq:crossover}) applies where the orbital part is proportional to $\lambda$, that is, in the visible; in the near infrared, where it saturates, the spin part dominates only if SOC is weak, as in KV$_2$Se$_2$O, whose spin part exceeds the orbital part there by a factor of about 60.

\section{Surfaces}
\label{sec:surfaces}

\subsection{Normal incidence: Hall sheets}

At normal incidence the bulk rotation is governed by the normal component of $\G(\q)$ with $\q$ along the unit surface normal $\nus$. A $\q$-independent, $\mathcal{T}$-odd Hall sheet conductance at the surface transforms like this component under every operation that keeps the surface, because $\G\cdot\nus$ contains $\q$ only quadratically. Wherever the bulk allows octupolar Faraday rotation, the surface therefore allows a Hall sheet, and two faces related by inversion contribute with the same sign, because inversion keeps the Hall conductance.

\begin{figure*}[t]
\includegraphics[width=\textwidth]{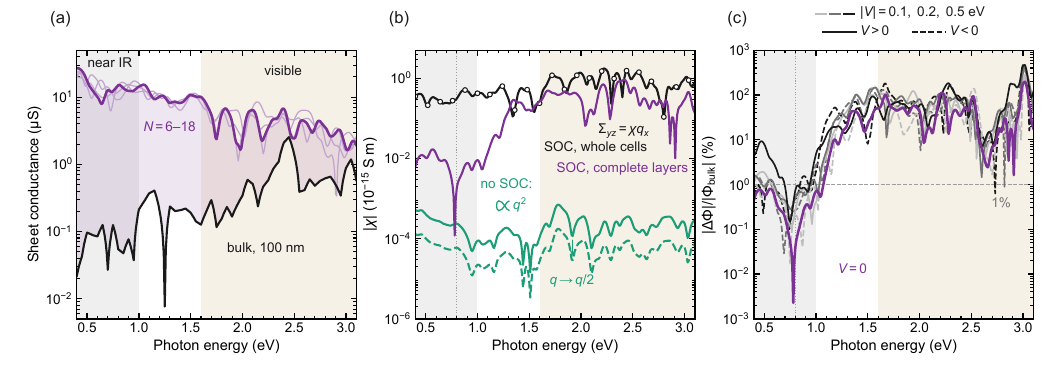}
\caption{\label{fig5}Surface terms. (a) CrSb(0$\bar{1}$10): $\q$-independent Hall sheet conductance of the two faces of slabs of $N=6$ to 18 cells ($N=18$: dark line) and bulk octupolar sheet conductance of a 100~nm film, $\hbar/\tau=0.05$~eV. (b) KV$_2$Se$_2$O(001): coefficient $\chi$ of the $\mathcal{T}$-odd surface sheet conductance linear in $q$, $\Sigma_{yz}=\chi q_x$, for slabs of six unit cells with and without SOC at $q_x=0.005$ (lines) and 0.0025~\AA$^{-1}$ (circles and dashed line), and for one face of a slab of six complete Se--V$_2$O--Se layers. (c) Relative change of the complex Kerr angles of KV$_2$Se$_2$O(001) by the surface term of a complete-layer face, $(|\Delta\Phi_\mathrm{s}|^2+|\Delta\Phi_\mathrm{p}|^2)^{1/2}/(|\Phi^\mathrm{bulk}_\mathrm{s}|^2+|\Phi^\mathrm{bulk}_\mathrm{p}|^2)^{1/2}$, at angle of incidence $\theta=60^\circ$ and azimuth $\varphi=0$ of the plane of incidence from [100], with an on-site potential $V$ on the outermost layer; $|V|=0.1$, 0.2, and 0.5~eV from light to dark, $V>0$ solid and $V<0$ dashed.}
\end{figure*}

In bulk-truncated slabs of CrSb(0$\bar{1}$10), the geometry of Fig.~\ref{fig3}(a), the Hall sheet conductance of the two faces is 8--27~$\mu$S in the near infrared and 1.7--10~$\mu$S in the visible [Fig.~\ref{fig5}(a)], and its rms value stays at 14--16~$\mu$S in the near infrared and 4.2--5.1~$\mu$S in the visible for slabs of 6 to 18 cells, so it comes from the surfaces. The bulk octupolar sheet conductance of a 100~nm film, the thickness times $\sigma^A_{zx}$ at the wave vector of the light, is smaller by factors from 1.4 at 2.45~eV to 66--1200 in the near infrared. The Faraday rotation of a film thin enough to transmit light is therefore dominated by the surface Hall sheets.

\subsection{Surface terms at oblique incidence and the deposited spin}

In reflection at oblique incidence three kinds of surface term enter to first order in $\q$: the normal and in-plane components of a $\q$-independent $\mathcal{T}$-odd axial sheet conductance, and a $\mathcal{T}$-odd symmetric sheet conductance $\Sigma_{ij}=\chi_{ijk}q_k$. The antisymmetric sheet conductance linear in $q$ is $\mathcal{T}$-even and does not change with the domain.

Spin conservation constrains these terms. Without SOC and for a conserving relaxation, $-\ii\omega\,\delta s+\nabla\cdot\mathbf{j}_\mathrm{s}=0$, with $\mathbf{j}_\mathrm{s}=\ds\,\mathbf{E}$ in the bulk. Equation~(\ref{eq:identity}) is this continuity equation inside the crystal. At a surface it fixes the spin per unit area that the spin current deposits, proportional to $\nus\cdot\ds\,\mathbf{E}/\omega$. Apart from the bound sheet current $\mathbf{M}\times\nus$ of the truncated spin magnetization, this deposited spin is the only source of SOC-free surface terms at orders $q^0$ and $q^1$, because a variation of $\ds$ near the surface produces only a dipole layer with no net spin and in-plane corrections of order $q^2$.

When $\ds\cdot\nus=0$ and $\nh\parallel\nus$, no spin is deposited and the spin magnetization, which points along $\nh$, leaves no bound sheet current, so the SOC-free response has no surface term at these orders. The SOC-free bulk term of Eq.~(\ref{eq:identity}) then contains only the in-plane components of $\q$, which the angle of incidence fixes, so it needs no boundary condition at the surface.

The SOC part has no such constraint, and its $\q$-independent terms must be removed by symmetry. The normal component $\G^\mathrm{sh}\cdot\nus$ of the axial sheet conductance $\G^\mathrm{sh}$ is reversed by a rotation about the normal combined with $\mathcal{T}$ and by a mirror containing the normal without $\mathcal{T}$; a surface that keeps such an operation, with no translation along the normal, forbids it. When $\nh\parallel\nus$, both kinds of operation exchange the two sublattices, and the condition becomes the existence of an operation that connects the sublattices without a translation along the normal. KV$_2$Se$_2$O(001) has one, a fourfold rotation combined with time reversal, $C_{4z}\mathcal{T}$, and its slabs give a Hall sheet below $2\times10^{-10}$~$\mu$S. In RuO$_2$ the fourfold screw axis and in CrSb the sixfold screw axis carry a translation of half a lattice period along $\mathbf{c}$. A single (001) or (0001) face then contains one sublattice, and the Hall sheet is allowed, with a sign set by the terminating sublattice: slabs of RuO$_2$(001) terminated by the same sublattice on both faces give 1.1--9.8~$\mu$S, those terminated by different sublattices cancel, and CrSb(0001) slabs give 2--19~$\mu$S. For an in-plane N\'eel vector the connection with the sublattices is lost: on CrSb(0$\bar{1}$10) the operations that connect the sublattices leave $\G^\mathrm{sh}\cdot\nus$ unchanged, whereas on RuO$_2$(110) the mirror $m_z$ and $C_{2[110]}\mathcal{T}$, which do not, forbid it.

\subsection{Conditions for a clean readout}

These results give three conditions for a clean optical readout of $\ds$: (i) $\nh$ lies along the surface normal and $\ds\cdot\nh=0$; (ii) every $\q$-independent $\mathcal{T}$-odd surface term, normal and in plane, is forbidden; (iii) SOC is weak enough for the SOC-free part to dominate. Table~\ref{tab:surfaces} applies them to ten surfaces. Only KV$_2$Se$_2$O(001) meets all three, condition (ii) through $C_{4z}\mathcal{T}$, which also survives the half-filled $\sqrt{2}\times\sqrt{2}$ K layer that cleaving leaves on this face~\cite{Gu2026arXiv}. RuO$_2$(001) meets condition (i) but keeps a Hall sheet on a single face, and the in-plane components of $\G^\mathrm{sh}$ survive on RuO$_2$(110), (100), and (101), on KV$_2$Se$_2$O(100), and on CrSb(11$\bar{2}$0).

\begin{table}[t]
\caption{\label{tab:surfaces}Surface terms and readout conditions. $\nh$ vs $\nus$: N\'eel vector parallel, perpendicular, or oblique to the surface normal; $|\ds\cdot\nus|$ relative to the largest component of $\ds$ (CrSb has no $\ds$); $\G^\mathrm{sh}$: normal and in-plane components of the $\q$-independent $\mathcal{T}$-odd sheet conductance, allowed (a) or forbidden (f); conditions (i)--(iii) of the text met ($\bullet$) or not ($\circ$), with dashes for CrSb, which has no $\ds$. The SOC-free part makes up 0, 0.27, and 1.02 of the near-infrared Faraday angle of CrSb, RuO$_2$, and KV$_2$Se$_2$O.}
\begin{ruledtabular}
\begin{tabular}{llccccc}
Material & Surface & $\nh$ vs $\nus$ & $|\ds\cdot\nus|$ & $\G^\mathrm{sh}$ & (i)\,(ii)\,(iii) \\
\hline
CrSb & (0001) & $\parallel$ & -- & a / f & --\,$\circ$\,--\\
 & (0$\bar{1}$10) & $\perp$ & -- & a / f & --\,$\circ$\,--\\
 & (11$\bar{2}$0) & $\perp$ & -- & f / a & --\,$\circ$\,--\\
RuO$_2$ & (001) & $\parallel$ & 0 & a / f & $\bullet\,\circ\,\circ$\\
 & (110) & $\perp$ & 1 & f / a & $\circ\,\circ\,\circ$\\
 & (100) & $\perp$ & 1 & f / a & $\circ\,\circ\,\circ$\\
 & (101) & oblique & 0.57 & f / a & $\circ\,\circ\,\circ$\\
KV$_2$Se$_2$O & (001) & $\parallel$ & 0 & f / f & $\bullet\,\bullet\,\bullet$\\
 & (100) & $\perp$ & 1 & f / a & $\circ\,\circ\,\bullet$\\
 & (110) & $\perp$ & 1 & f / f & $\circ\,\bullet\,\bullet$\\
\end{tabular}
\end{ruledtabular}
\end{table}

\subsection{KV$_2$Se$_2$O(001): the $q$-linear term and the surface potential}

On KV$_2$Se$_2$O(001) the only domain-odd surface term up to first order in $\q$ is the symmetric one, $\Sigma_{xz}=\chi q_y$ and $\Sigma_{yz}=\chi q_x$. It follows the same $\cos2\varphi$ dependence on the azimuth of the plane of incidence as the bulk $\beta$ term, so it can only be compared in size. We use two kinds of slab: six whole unit cells, whose two faces end differently, and six complete Se--V$_2$O--Se layers, whose faces correspond to the cleaved surface. In the whole-cell slabs [Fig.~\ref{fig5}(b)], $\chi$ with SOC changes by at most 11\% when $q_x$ is halved, whereas without SOC it is $4\times10^{-5}$ to $3.5\times10^{-3}$ of that value and falls fourfold. The SOC-free $\Sigma_{yz}$ is therefore of order $q_x^3$, as spin conservation requires for a face with $\ds\cdot\nus=0$.

For one face of the complete-layer slabs, the surface term changes the oblique-incidence Kerr angles by 0.24\% between 0.4 and 1.0~eV, 18\% between 1.0 and 1.6~eV, and 13\% between 1.6 and 3.1~eV (rms, $\theta=60^\circ$). The model contains no Wannier functions on K, so the cleaved K layer enters only through its effect on the potential of the outermost layer. We represent it by an on-site potential $V$ added to all orbitals of the outermost Se--V$_2$O--Se layer on both faces. Such a potential depends only on the coordinate along the normal, keeps every operation of the slab, and changes only the size of the allowed terms. For $|V|\le0.5$~eV, $\chi$ at 0.8~eV grows by factors of 5--19, because at $V=0$ it passes close to a zero there, but the change of the Kerr angles stays below 0.8\% at 0.8~eV and below 1.3\% (rms) between 0.4 and 1.0~eV [Fig.~\ref{fig5}(c)]. The SOC-free $\chi$ stays below 1\% of the value with SOC (rms, 0.4--1.0~eV) for $V=0$ and $\pm0.5$~eV. The surface term is small in the near infrared because it comes only from SOC, while the bulk response there is the SOC-free spin part. Above 1.0~eV, where the orbital part is large, the surface term changes the Kerr angles by 13--18\% (rms) already for $V=0$ and by up to 50\% (rms between 1.0 and 1.6~eV) for $|V|\le0.5$~eV, so the readout of $\ds$ is confined to the near infrared.

\section{Reading out $\ds$ in KV$_2$Se$_2$O}
\label{sec:readout}

\begin{figure*}[t]
\includegraphics[width=\textwidth]{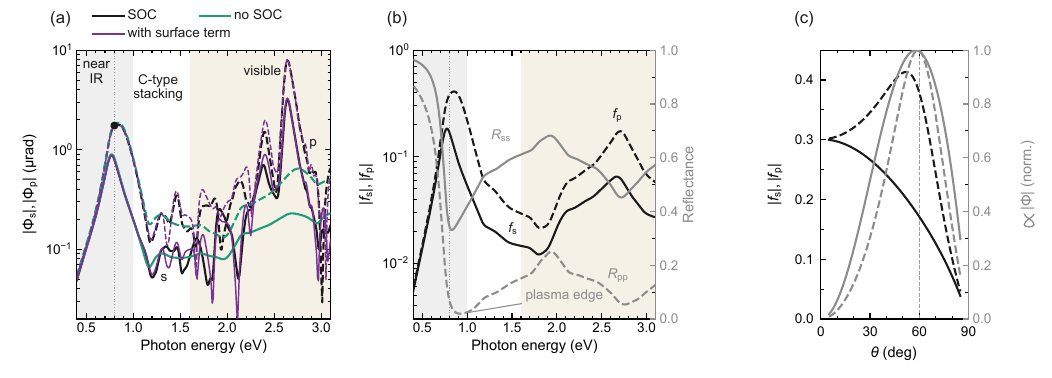}
\caption{\label{fig6}Readout on KV$_2$Se$_2$O(001), C-type stacking, $\hbar/\tau=0.05$~eV. (a) Moduli of the domain-odd Kerr angles $|\Phi_\mathrm{s}|$ (solid) and $|\Phi_\mathrm{p}|$ (dashed) at $\theta=60^\circ$ and $\varphi=0$, with SOC, without SOC, and with SOC plus the surface term of a complete Se--V$_2$O--Se face. (b) Moduli of the factors $f_\mathrm{s,p}$ of Eq.~(\ref{eq:fsp}) (left axis) and the reflectances $R_\mathrm{ss}=|r_\mathrm{ss}|^2$ and $R_\mathrm{pp}=|r_\mathrm{pp}|^2$ (right axis) at $\theta=60^\circ$. (c) $|f_\mathrm{s,p}|$ versus the angle of incidence at 0.8~eV, the working point marked by the dot in (a) (left axis), and $|f_\mathrm{s,p}|\sin^2\theta$ normalized to its maximum (right axis).}
\end{figure*}

\subsection{Kerr spectra}

The $\beta$ term of Eq.~(\ref{eq:forms}) contains only the in-plane components of $\q$. For light incident at angle $\theta$ in a plane at azimuth $\varphi$ from [100], with in-plane wave vector $(\omega/c)\sin\theta\,(\cos\varphi,\sin\varphi)$, Eqs.~(\ref{eq:deps_general}) and (\ref{eq:identity}) give
\begin{equation}
\delta\varepsilon_{xy}=-\frac{1}{2}\,\sin^2\theta\,\cos2\varphi\;\frac{\ds_{xx}(\omega)}{\varepsilon_0\omega_C}
\label{eq:deps}
\end{equation}
for the SOC-free part. The domain-odd Kerr angles therefore follow $\cos2\varphi$, vanish for the plane of incidence along [110], and grow as $\sin^2\theta$ at small $\theta$~\cite{Letter}. At $\theta=60^\circ$ and 0.8~eV their moduli are 0.80 and 1.75~$\mu$rad, with rotations of 0.76 and 0.36~$\mu$rad [Fig.~\ref{fig6}(a)]. At every energy in the near infrared the SOC-free model reproduces them within 6\%, the SOC-induced $\alpha$ term changes them by less than 3\%, and the surface term of a complete-layer face by less than 1\%.

\subsection{Inversion factors}

To first order in $\delta\varepsilon_{xy}$ the amplitude converted between s and p polarization is the overlap of the two waves refracted into the crystal, weighted by $\delta\varepsilon_{xy}$~\cite{Zak1990JMMM}. For the uniaxial crystal with its optic axis and $\nh$ along the normal, and in units of the vacuum wave number $\omega/c$, the ordinary (s) and extraordinary (p) waves have normal wave vectors $q_\mathrm{o}=(\varepsilon_{xx}-\sin^2\theta)^{1/2}$ and $q_\mathrm{e}=(\varepsilon_{xx}-\sin^2\theta\,\varepsilon_{xx}/\varepsilon_{zz})^{1/2}$. Their transmitted amplitudes are $t_\mathrm{s}=2\cos\theta/(\cos\theta+q_\mathrm{o})$ for the field $E_y$ of the s wave and $E^\mathrm{e}_x=2q_\mathrm{e}\cos\theta/(\varepsilon_{xx}\cos\theta+q_\mathrm{e})$ for the field $E_x$ of the p wave, per unit incident amplitude. The Kerr angles are then $\Phi_\mathrm{s,p}=f_\mathrm{s,p}\,\delta\varepsilon_{xy}$ with
\begin{equation}
f_\mathrm{s}=\frac{t_\mathrm{s}E^\mathrm{e}_x}{2\cos\theta\,(q_\mathrm{o}+q_\mathrm{e})\,r_\mathrm{ss}},\qquad
f_\mathrm{p}=\frac{t_\mathrm{s}E^\mathrm{e}_x}{2\cos\theta\,(q_\mathrm{o}+q_\mathrm{e})\,r_\mathrm{pp}},
\label{eq:fsp}
\end{equation}
where $r_\mathrm{ss}=(\cos\theta-q_\mathrm{o})/(\cos\theta+q_\mathrm{o})$ and $r_\mathrm{pp}=(\varepsilon_{xx}\cos\theta-q_\mathrm{e})/(\varepsilon_{xx}\cos\theta+q_\mathrm{e})$. A rotation about the normal leaves the antisymmetric $\delta\varepsilon_{xy}$ unchanged, so $f_\mathrm{s,p}$ do not depend on $\varphi$.

The common factor $t_\mathrm{s}E^\mathrm{e}_x/[2\cos\theta\,(q_\mathrm{o}+q_\mathrm{e})]$ of Eq.~(\ref{eq:fsp}) is largest near 0.76~eV, close to the minimum of $|\varepsilon_{xx}|$, and near the same energy the unconverted reflection amplitudes $r_\mathrm{ss}$ and $r_\mathrm{pp}$ in the denominators become small. The Kerr angles are therefore largest near the screened plasma edge, where the reflectances drop to their minima at 0.83~eV ($R_\mathrm{ss}$) and 0.93~eV ($R_\mathrm{pp}$) [Fig.~\ref{fig6}(b)]. At 0.8~eV, with $\varepsilon_{xx}=1.34+2.08\ii$ and $\varepsilon_{zz}=5.53+0.40\ii$, $f_\mathrm{s}=0.026+0.169\ii$ and $f_\mathrm{p}=-0.378+0.023\ii$. Since the plasma edge sharpens with the relaxation time, the angles grow with $\tau$; doubling $\hbar/\tau$ to 0.1~eV roughly halves them. The factors change by less than a factor of two up to $60^\circ$ [Fig.~\ref{fig6}(c)], so $|f_\mathrm{s,p}|\sin^2\theta$, which sets the signal, is largest at $\theta=58$--$59^\circ$ ($\hbar/\tau=0.05$~eV) and 60--$63^\circ$ (0.1~eV).

Combining Eqs.~(\ref{eq:deps}) and (\ref{eq:fsp}),
\begin{equation}
\ds_{xx}(\omega)=-\frac{2\varepsilon_0\omega_C\,\Phi_\mathrm{s}}{f_\mathrm{s}\sin^2\theta\,\cos2\varphi},
\label{eq:inversion}
\end{equation}
and likewise for $\Phi_\mathrm{p}$, up to the $\alpha$ term (below 3\% in the near infrared). Equation~(\ref{eq:inversion}) uses the prefactor $1/\omega$ of Eq.~(\ref{eq:identity}), which holds for the particle-conserving relaxation of a real crystal. For spectra computed with a constant broadening, as ours, its right side is multiplied by $(\omega+\ii/\tau)/\omega$ (Sec.~\ref{sec:relaxation}). Rotation and ellipticity give the complex $\Phi_\mathrm{s,p}$, and ellipsometry gives $\varepsilon_{xx}$ and $\varepsilon_{zz}$ and thus $f_\mathrm{s,p}$, so Eq.~(\ref{eq:inversion}) yields the complex $\ds_{xx}(\omega)$. The result depends more on $\varepsilon_{xx}$ than on $\varepsilon_{zz}$: changing $\varepsilon_{zz}$ by 20\% changes the Kerr angles by less than 1.5\%, and changing $\varepsilon_{xx}$ by 5\% changes them by up to 7.4\%.

\subsection{Drude weights and the dc spin-splitter ratio}

Because the near-infrared $\ds_{xx}$ of KV$_2$Se$_2$O is intraband (Sec.~\ref{sec:spectra}), Eq.~(\ref{eq:inversion}) gives $\Delta D_{xx}$ through $\ds_{xx}\simeq\ii\Delta D_{xx}/(\omega+\ii/\tau)$. Divided by the Drude weight $D_{xx}$ from ellipsometry, it yields the dc spin-splitter ratio $\ds_{xx}/\sigma_{xx}$ for a spin-independent relaxation time, 0.80 in our model. The optical measurement thus gives a transport property of the altermagnet, not only the presence of the order. RuO$_2$(001), in contrast, fails conditions (ii) and (iii): its $\varphi$-independent Hall sheet exceeds the bulk $2\varphi$ term in $\Phi_\mathrm{s}$ by a factor of at least 20, and the bulk term contains a comparable SOC-induced part that depends on $q_z$ and hence on the termination~\cite{Letter}.

\subsection{Stacking, domains, and detection}

The Kerr signal also tests the debated stacking of KV$_2$Se$_2$O. Our model has the C-type stacking~\cite{Jiang2025NatPhys}, with the same N\'eel vector in all V$_2$O layers. In the G-type stacking reported by neutron diffraction~\cite{Sun2025PRB}, adjacent layers have opposite N\'eel vectors, so the bulk $\ds$ and octupolar response vanish, and the alternating layers leave $|\tan(q_z\ell)|=0.4\%$ of the C-type signal at 0.8~eV, with $q_z$ the normal wave vector of the ordinary mode and $\ell$ the layer spacing. Spin-polarized scanning tunneling microscopy identified both stackings on cleaved surfaces~\cite{Gu2026arXiv}, and a spatially resolved Kerr measurement should find the near-infrared signal only in C-type regions.

The magnetic point group $4'/mm'm$ allows piezomagnetism $M_z\propto u_{xx}-u_{yy}$, with $u_{ij}$ the strain, so field cooling under uniaxial strain along [100] can select one domain.

Sagnac interferometers detect only nonreciprocal rotations, which here are odd in the N\'eel vector. They resolved a few hundred nanoradians at oblique incidence~\cite{Dodge1996JAP} and reached 0.1~$\mu$rad$/\sqrt{\mathrm{Hz}}$ in the polar geometry~\cite{Xia2006APL}, that is, 0.1~$\mu$rad for 1~s of averaging, below the rotations of 0.76 and 0.36~$\mu$rad expected at 0.8~eV.

\section{Conclusions}
\label{sec:conclusions}

Without SOC, the continuity equation of each spin ties the octupolar magneto-optical response of an altermagnet to its spin-splitter conductivity. SOC adds orbital currents generated by $\lambda L_zS_z$ that grow with $\lambda$ and dominate the visible response, so that the spin part, and with it $\ds$, can be read out in the near infrared of a weak-SOC altermagnet on a face normal to the N\'eel vector that collects no spin and forbids $\q$-independent surface terms. Octupolar magneto-optics thereby joins transport as a probe of spin-dependent conduction: it measures the complex $\ds(\omega)$ at optical frequencies and, through its Drude part, the dc spin-splitter ratio. For a new altermagnet, the symmetry class fixes the form of $\ds$, and the surface symmetry and Eq.~(\ref{eq:crossover}) identify the faces and the frequency range for its optical readout. In C-type KV$_2$Se$_2$O this readout is the near-infrared Kerr angle of a (001) face at oblique incidence, with the sample rotated about its normal.

\begin{acknowledgments}
This work was supported by the Natural Science Foundation of Shandong Province (Grant No.~ZR2023QA106), the Overseas Visiting Scholar Program of Jining Medical University, and the Faculty Domestic Visiting Program of Jining Medical University. S.V.C. acknowledges support from the MacDiarmid Institute for Advanced Materials and Nanotechnology. The calculations were performed on the R\=apoi cluster of Victoria University of Wellington.
\end{acknowledgments}

\section*{Data availability}
The data that support the findings of this article are available from the authors upon reasonable request.

\appendix

\section{Electronic structure and Wannier models}
\label{app:models}

Density functional calculations used Quantum ESPRESSO~\cite{Giannozzi2017JPCM} with the PBE functional~\cite{Perdew1996PRL}, fully relativistic PseudoDojo pseudopotentials~\cite{vanSetten2018CPC}, and SOC, with the N\'eel vector along $\mathbf{c}$, as reported for KV$_2$Se$_2$O~\cite{Gu2026arXiv}. CrSb (NiAs structure, lattice constants 4.103 and 5.463~\AA) and KV$_2$Se$_2$O ($P4/mmm$, 3.9698 and 7.3369~\AA, C-type order, relaxed Se height) were computed without $U$. RuO$_2$ (rutile, 4.4919 and 3.1066~\AA) was computed with Hubbard $U=2.5$~eV and Hund's $J=0.5$~eV on Ru $4d$, which gives $\pm0.54~\mu_\mathrm{B}$ on Ru. The V moment of KV$_2$Se$_2$O is $\pm1.42~\mu_\mathrm{B}$.

Spinor Wannier functions~\cite{Pizzi2020JPCM}, with their numbers in parentheses, were built from Cr $s,d$ and Sb $p$ (36), Ru $d$ and O $p$ (44), and V $d$, Se $p$, and O $p$ (38) orbitals. The frozen windows extend 3--3.5~eV above the Fermi level (2.97~eV for KV$_2$Se$_2$O, so that its spectra above about 3~eV involve final states from the disentangled subspace). The Hamiltonian and the position matrix were symmetrized together under the magnetic space group and split into parts even and odd in the N\'eel vector. Symmetrizing the position matrix is necessary: before it, the Wannier connection $\mathbf{A}(\mathbf{k})$ of CrSb violates the symmetry by up to 60\%, much more than the Hamiltonian.

The SOC-free models were built from collinear calculations of each spin, with the Wannier functions of the two spins interleaved into one spinor model without matrix elements between the spins. For KV$_2$Se$_2$O the Hamiltonian and position matrix of each spin were taken real, as the spinless time reversal of each block requires. The atomic couplings fitted to the on-site blocks of the SOC models are $\lambda=0.390$ (Sb $5p$) and 0.031~eV (Cr $3d$) in CrSb, 0.208 (Ru $4d$) and 0.006~eV (O $2p$) in RuO$_2$, and 0.025 (V $3d$), 0.208 (Se $4p$), and 0.015~eV (O $2p$) in KV$_2$Se$_2$O.

The finite-$\q$ meshes are $96\times96\times72$ for CrSb, $96\times96\times139$ ($\q\parallel\hat{\mathbf{x}}+\hat{\mathbf{y}}$) and $72\times72\times104$ ($\q\parallel\hat{\mathbf{x}}+\hat{\mathbf{z}}$, and both directions for halved $\lambda_\mathrm{Ru}$) for RuO$_2$, and $108\times108\times56$ for KV$_2$Se$_2$O, at 300~K. The SOC scans of CrSb use $72\times72\times54$ at 1200~K and the KV$_2$Se$_2$O model comparisons $84\times84\times44$ at 300~K. The spin-resolved conductivities of Sec.~\ref{sec:spin} use the meshes of the corresponding finite-$\q$ runs. Surface terms were computed for slabs cut from the bulk Wannier models, with in-plane meshes of $32\times24$ for CrSb(0$\bar{1}$10) and $24\times24$ for the (001) faces of RuO$_2$ and KV$_2$Se$_2$O, Fermi smearing at 1200~K, and the $\q$-linear term from slab calculations at $\pm\q$ in the plane, with the current resolved into the two halves of the slab. In the Kerr calculations the surface terms were included as a layer of one lattice constant on top of the bulk.

\section{Numerical convergence}
\label{app:convergence}

\begin{figure*}[t]
\includegraphics[width=\textwidth]{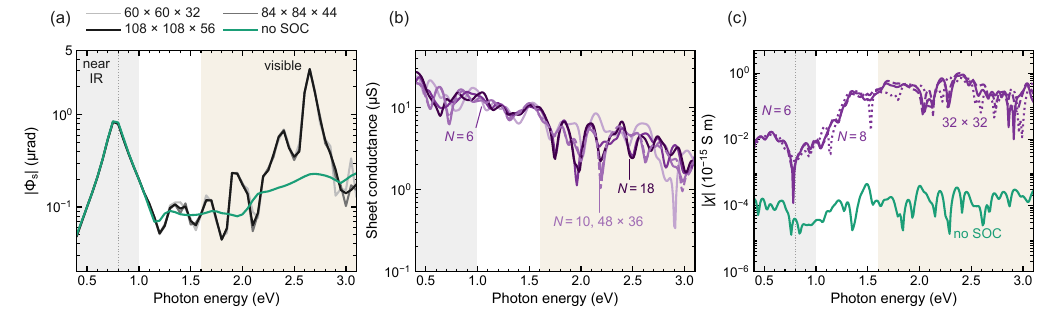}
\caption{\label{fig7}Convergence. (a) $|\Phi_\mathrm{s}|$ of KV$_2$Se$_2$O(001) at $\theta=60^\circ$, $\varphi=0$, $\hbar/\tau=0.05$~eV, for three $\mathbf{k}$ meshes with SOC and for the finest mesh without SOC. (b) Hall sheet conductance of CrSb(0$\bar{1}$10) slabs of $N=6$ to 18 cells on a $32\times24$ mesh and of $N=10$ cells on a $48\times36$ mesh. (c) $|\chi|$ of one complete-layer face of KV$_2$Se$_2$O(001) for slabs of $N=6$ and 8 layers on a $24\times24$ mesh, for $N=6$ on a $32\times32$ mesh, and for $N=6$ without SOC.}
\end{figure*}

Figure~\ref{fig7} summarizes the convergence of the quantities that enter the conclusions. In the bulk calculations for CrSb and RuO$_2$ the components that Eq.~(\ref{eq:forms}) forbids come out below $2\times10^{-10}$ of the allowed ones. For KV$_2$Se$_2$O the bulk Kerr angles on the $84\times84\times44$ and $108\times108\times56$ meshes differ by 0.1\% in the near infrared, 4.1\% between 1.0 and 1.6~eV, and 2.6\% in the visible [Fig.~\ref{fig7}(a)]. The Hall sheet conductance of CrSb(0$\bar{1}$10) changes by 5\% from the $32\times24$ to the $48\times36$ mesh for ten cells [Fig.~\ref{fig7}(b)]. The $\chi$ of a complete-layer face of KV$_2$Se$_2$O(001) changes in shape by 26\% from six to eight layers and by 50\% from the $24\times24$ to the $32\times32$ mesh [Fig.~\ref{fig7}(c)], but the change of the near-infrared Kerr angles that it produces stays between 0.2 and 0.3\%, and for $V=0.5$~eV between 1.19 and 1.20\% (rms, 0.4--1.0~eV).

The covariant vertices of Eq.~(\ref{eq:Jorb}) change the octupolar response relative to the point-like vertex by 3.5--5\% (rms) in RuO$_2$ and by 11--13\% in CrSb, with 14\%, 25\%, and 11\% in the OO, OS, and OL channels of CrSb. These are relative rms differences over 0.4--3.6~eV for $\hbar/\tau=0.05$ and 0.1~eV. The modulus of the covariant response divided by that of the point-like one stays between 0.95 and 1.05 below 2~eV in CrSb and between 0.95 and 1.06 from 0.4 to 3.0~eV in RuO$_2$; in CrSb the covariant response is smaller by up to 12\% near 2.5~eV. The closed form of Eq.~(\ref{eq:fsp}) agrees with the $4\times4$ transfer-matrix calculation to $2\times10^{-13}$ over 0.4--3.6~eV at $\theta=60^\circ$ and to $10^{-12}$ for angles of incidence from $20^\circ$ to $85^\circ$ at 0.8~eV.

\bibliography{references}

\end{document}